\documentclass[11pt,a4paper]{article}

\usepackage[utf8]{inputenc}
\usepackage[T1]{fontenc}
\usepackage{amsmath,amssymb,amsthm}
\usepackage{booktabs}
\usepackage{hyperref}
\usepackage{geometry}
\usepackage{cite}
\usepackage{array}
\usepackage{xcolor}
\usepackage{tikz}
\usepackage{float}
\usepackage[font=small,labelfont=bf,skip=4pt]{caption}
\newtheorem*{mainresult}{Main Result}
\newtheorem{lemma}{Lemma}

\newcommand{\TOF}{\mathrm{TOF}}
\newcommand{\cf}{c^{*}}

\newcommand{\cyl}{0.62cm}
\newcommand{\rT}{0.13cm}
\newcommand{\rC}{0.065cm}
\newcommand{\wlab}{\scriptsize}
\newcommand{\circuit}[2][0.66cm]{\begin{tikzpicture}[x=#1,y=\cyl,line width=0.5pt,baseline=(current bounding box.center)]#2\end{tikzpicture}}
\newcommand{\wiresfive}[6]{\foreach \k/\o in {1/#2,2/#3,3/#4,4/#5,5/#6}{\pgfmathtruncatemacro{\i}{\k-1}
  \draw (0.35,{1-\k}) -- ({#1+0.65},{1-\k});
  \node[left,inner sep=1.5pt] at (0.35,{1-\k}) {\wlab$x_{\i}$};
  \node[right,inner sep=1.5pt] at ({#1+0.65},{1-\k}) {\wlab$y_{\o}$};}}
\newcommand{\vln}[3]{\draw (#1,{1-#2}) -- (#1,{1-#3});}
\newcommand{\ctl}[2]{\fill (#1,{1-#2}) circle[radius=\rC];}
\newcommand{\tgt}[2]{\draw[fill=white] (#1,{1-#2}) circle[radius=\rT];
  \draw ([xshift=-\rT]#1,{1-#2}) -- ([xshift=\rT]#1,{1-#2})
        ([yshift=-\rT]#1,{1-#2}) -- ([yshift=\rT]#1,{1-#2});}
\newcommand{\gN}[2]{\tgt{#1}{#2}}
\newcommand{\gC}[3]{\vln{#1}{#2}{#3}\tgt{#1}{#3}\ctl{#1}{#2}}
\newcommand{\gT}[4]{\vln{#1}{#2}{#3}\vln{#1}{#3}{#4}\tgt{#1}{#4}\ctl{#1}{#2}\ctl{#1}{#3}}

\let\oldthebibliography\thebibliography
\renewcommand{\thebibliography}[1]{\oldthebibliography{#1}\setlength{\itemsep}{0.5pt}\setlength{\parskip}{0pt}}

\title{\vspace{-1.2cm}The Ascon S-box Needs Exactly 15 NCT Gates}

\author{Kamil Szczepanik \qquad Krzysztof Podlaski\\[0.6ex]
{\normalsize Faculty of Physics and Applied Informatics, University of Lodz, Lodz, Poland}}

\date{}

\begin{document}

\maketitle

\begin{abstract}
We determine the minimum number of gates of a reversible circuit for the 5-bit S-box of Ascon, the NIST
lightweight cryptography standard, over the gate library NOT, CNOT and 2-controlled Toffoli (NCT) without ancilla
lines, with every output allowed to appear on any line.
Lin et al.\ and Guo et al.\ proved, with SAT and SMT solvers, that no circuit of at most 12 gates exists, and the
shortest published circuit has 16 gates, so the optimum lay between 13 and~16.
We prove that it is~15: we give a circuit of 15 gates (1 NOT, 6 CNOT, 8 Toffoli), and we show by an exhaustive
meet-in-the-middle search that no circuit of at most 14 gates exists.
A complete scan of the 15-gate circuits shows that none of them has fewer than 8 Toffoli gates.
The search uses a table of all $7.54 \times 10^{12}$ functions computable with at most 7 gates, stored as
$2.62 \times 10^{8}$ classes under a group of $28{,}800$ symmetries of the gate count; excluding 14 gates took
7~hours on a single 12-core desktop processor.
The same program reproduces the known optimum of 13 gates for the KECCAK $\chi$ S-box in 20 minutes.
\end{abstract}

% ============================================================
\section{Introduction}
\label{sec:intro}
% ============================================================

Grover's algorithm~\cite{grover1996} applied to a block cipher evaluates the cipher as a reversible quantum circuit,
and the cost of the attack grows with the size of that circuit.
For the S-boxes, the small nonlinear permutations at the core of most ciphers, this motivates the search for
reversible circuits with as few gates as possible.
The usual setting is the NCT library (NOT, CNOT, and the Toffoli gate with two controls) on exactly as many lines
as the S-box has bits, with the outputs allowed to end on any line, since a relabeling of lines costs nothing in
a circuit~\cite{lin2026sat,guo2026smt}.

For 4-bit S-boxes such optima are routine; all $16!$ reversible 4-bit functions were classified by
Golubitsky and Maslov~\cite{golubitsky2010}.
For 5 bits the space has $32! \approx 2.6 \times 10^{35}$ functions, and exact results have so far come from SAT and
SMT encodings that ask whether a circuit of exactly $G$ gates exists~\cite{grosse2009exact,lin2026sat,guo2026smt}.
Guo et al.~\cite{guo2026smt} proved this way that the S-box $\chi$ of KECCAK needs exactly 13 gates; the proof that no
12-gate circuit exists took about two months of solver time.
For the S-box of Ascon~\cite{dobraunig2021ascon,nist2025ascon}, standardized by NIST in 2025, Lin
et al.~\cite{lin2026sat} and Guo et al.~\cite{guo2026smt} showed that no circuit of at most 12 gates exists, and Guo
et al.\ gave circuits of 19, 18 and 16 gates~\cite[Table~10]{guo2026smt}.
The optimum was thus known to lie between 13 and~16.

\begin{mainresult}
The 5-bit S-box of Ascon has a circuit of 15 NCT gates on five lines with outputs on arbitrary lines, and no such
circuit of at most 14 gates.
\end{mainresult}

The circuit is shown in Figure~\ref{fig:circuit}.
It has one gate fewer than the circuit of Guo et al.\ and uses 1 NOT, 6 CNOT and 8 Toffoli gates (theirs: 3, 6
and~7).
No circuit of 15 gates has fewer than 8 Toffoli gates (Section~\ref{sec:results}).
The proof of the lower bound is computational, and it uses a different method than the solver-based bounds: a table
of all functions of at most 7 gates, built by breadth-first search from the identity and reduced by the symmetries of
the gate count, and an exhaustive meet-in-the-middle search around the S-box (Section~\ref{sec:method}), whose
correctness rests on Lemma~\ref{lem:mitm}.

% ============================================================
\section{Setting}
\label{sec:setting}
% ============================================================

A circuit on five lines computes a permutation of $\{0,1\}^5$.
The NCT library on five lines has 55 gates: 5 NOT gates, 20 CNOT gates and 30 Toffoli gates $\TOF(a,b;t)$, which flip
line $t$ when lines $a$ and $b$ carry~1.
Every gate is its own inverse and an even permutation of $\{0,1\}^5$.
\paragraph{Fixed and free outputs.}
For a permutation $g$ let $c(g)$ be the least number of gates of a circuit computing $g$ with \emph{fixed outputs}:
output bit $j$ of $g$ is read from line $j$ at the end of the circuit.
With \emph{free outputs} each output bit may end on any line, since the lines can be relabeled at no cost.
A line relabeling $\pi$ is one of the $5! = 120$ permutations of the lines, acting on $\{0,1\}^5$ by permuting the
bits; a circuit for $\pi \circ f$ computes $f$ with its output bits read from permuted lines.
With free outputs, functions that differ only by a permutation of their output bits, $f$ and $\pi \circ f$, are
therefore counted as one, and the gate count of $f$ with free outputs is
\[
\cf(f) = \min_{\pi} c(\pi \circ f).
\]
This is the measure of Lin et al.\ and Guo et al.\ (their output constraint requires each output bit of $f$ to appear
on some line at the end of the circuit~\cite[Section~3.1.5]{guo2026smt}).
Always $\cf(f) \le c(f)$.

\begin{table}[H]
\centering
\caption{Classes and functions of free-output gate count $\cf = k$ on five lines (55 NCT gates); classes are
defined below.
Each class with $\cf = 0$ consists of the 120 line relabelings.}
\label{tab:layers}
\begin{tabular}{rrr}
\toprule
$k$ & classes & functions \\
\midrule
0 & 1 & 120 \\
1 & 3 & 6,600 \\
2 & 27 & 262,200 \\
3 & 440 & 9,089,400 \\
4 & 10,905 & 289,972,800 \\
5 & 310,054 & 8,765,928,120 \\
6 & 8,916,086 & 255,615,329,400 \\
7 & 252,794,413 & 7,271,190,026,400 \\
\midrule
$\le 7$ & 262,031,929 & 7,535,870,615,040 \\
\bottomrule
\end{tabular}
\end{table}

\paragraph{Symmetries.}
Relabeling the lines of a circuit for $g$ by $\sigma$ gives a circuit with the same number of gates for
$\sigma g \sigma^{-1}$.
Reversing a circuit for $g$ gives a circuit for $g^{-1}$ with the same number of gates, because every NCT gate is its
own inverse: if $g = g_L \cdots g_2 g_1$ with gates $g_i$, then $g^{-1} = g_1^{-1} g_2^{-1} \cdots g_L^{-1} =
g_1 g_2 \cdots g_L$, which is the same gates applied in the opposite order.
Hence $\cf(\pi f \sigma) = \cf(f)$ for all relabelings $\pi, \sigma$ and $\cf(f^{-1}) = \cf(f)$, since
$\pi' \pi f \sigma = (\pi' \pi \sigma)\,(\sigma^{-1} f \sigma)$ and
$\pi f^{-1} = \pi\,(\pi f)^{-1}\pi$ with a circuit of $c(\pi f)$ gates for $(\pi f)^{-1}$.
The maps $f \mapsto \pi f \sigma$ and $f \mapsto f^{-1}$ generate a group of order
$120 \cdot 120 \cdot 2 = 28{,}800$ acting on the $32!$ functions, and $\cf$ is constant on its orbits, called
\emph{classes} below.

\paragraph{The Ascon S-box.}
With the input bits $(x_0,\dots,x_4)$, $x_0$ the most significant bit, read as an input value $x \in \{0,\dots,31\}$,
the S-box is~\cite{dobraunig2021ascon,nist2025ascon}
\begin{align*}
S = (&4, 11, 31, 20, 26, 21, 9, 2, 27, 5, 8, 18, 29, 3, 6, 28,\\
     &30, 19, 7, 14, 0, 13, 17, 24, 16, 12, 1, 25, 22, 10, 15, 23).
\end{align*}
We computed this table from the bit-sliced instructions of the specification and checked it entry by entry
against the table in~\cite[Appendix~B]{guo2026smt}.
$S$ is an even permutation, so it is reachable with the NCT library.

% ============================================================
\section{Method}
\label{sec:method}
% ============================================================

\paragraph{Table.}
A breadth-first search from the identity over classes computes every class with $\cf \le K$ for $K = 7$.
A class is stored by its smallest image under the 28,800 symmetries (as five 32-bit truth tables).
The neighbours of a class are obtained by appending one gate to its representative and to the inverse of the
representative; the second case covers a gate placed at the input side.
Table~\ref{tab:layers} gives the layers: 262,031,929 classes covering $7.54 \times 10^{12}$ functions,
built in 7.5 minutes with 10.7 GB of memory.
For $K \le 5$ the same program also builds the table of the fixed-output count $c$ (classes under the 240
symmetries $g \mapsto \sigma g \sigma^{-1}$ and inversion); every class of either table satisfies
$\cf(f) = \min_\pi c(\pi f)$, with no exception among the 321,430 and 348,152 classes.

\paragraph{Meet in the middle.}
Let $T$ be the permutation to be synthesized, called the target (here the S-box $S$).
Below, ``the table'' is the table of Table~\ref{tab:layers}: all classes with $\cf \le K$.
For each radius $r = 1, 2, \dots$ the search runs over every function $a$ with $\cf(a) = r$, up to a relabeling of
its output bits, and looks up the class of the composition $b = a \circ T$ in the table.
A \emph{hit} is a composition whose class is in the table.
A hit gives $T = a^{-1} \circ b$, hence a circuit of at most $r + K$ gates: a circuit for $b$ followed by the
reversed circuit for $a$, with the output relabelings moved to the end.
Since every function $a$ of the radius is tried, \emph{no hit} at radius $r$ is not a failure to find a circuit: no
composition $a \circ T$ with $\cf(a) = r$ lies in the table, and Lemma~\ref{lem:mitm} turns this into the
nonexistence of short circuits.
The functions $a$ are produced from the classes of the layer $r$ as the representative and its inverse under the
120 conjugations $\sigma(\cdot)\sigma^{-1}$; the output relabeling $\pi$ of $a$ can be left out because
$\cf(\pi a T) = \cf(a T)$.

\begin{lemma}
\label{lem:mitm}
If the class of $T$ is not in the table (that is, $\cf(T) > K$) and the search has no hit at any radius
$r = 1, \dots, R$ with $R \le K$, then $\cf(T) > K + R$: no circuit of at most $K + R$ gates computes $T$ with free
outputs.
\end{lemma}

\begin{proof}
Suppose $\cf(T) = L$ with $K < L \le K + R$ and take a circuit of $L$ gates for $\pi T$.
Split it after its first $K$ gates: $\pi T = u \circ v$ with $v$ computed by the first $K$ gates and $u$ by the last
$r = L - K$ gates, $1 \le r \le R$.
Put $a = u^{-1}\pi$, so that $a \circ T = v$.
Then $\cf(v) \le K$, so the class of $v$ is in the table.
Also $\cf(a) = \cf(u^{-1}) \le r$.
If $\cf(a) < r$, some $\pi' a$ has a circuit of fewer than $r$ gates, and
$T \pi'^{-1} = (\pi' a)^{-1} \circ (\pi' v \pi'^{-1})$ has a circuit of fewer than $L$ gates (the circuit for $v$
with relabeled lines, then the reversed circuit for $\pi' a$); since $\cf(T \pi'^{-1}) = \cf(T)$, this contradicts
$\cf(T) = L$.
So $\cf(a) = r$, and the search at radius $r$ meets $a$ up to an output relabeling, which does not change the class
of $a \circ T$: a hit.
\end{proof}

A hit at the first radius $r$ after radius $r - 1$ was exhausted is therefore optimal.
For $r = K + 1$ the functions $a$ are generated as $g \circ h$ with $h$ in the layer $K$ and $g$ one of the 55 gates;
this radius is not needed for the lower bound; it finds the circuits of $2K + 1$ gates, and every circuit found is
checked by simulating it on all 32 input values.

\begin{table}[H]
\centering
\caption{Meet-in-the-middle search for the Ascon S-box with the table of Table~\ref{tab:layers} ($K = 7$).
A composition is one function $a \circ T$ and one table lookup.}
\label{tab:search}
\begin{tabular}{rlrr}
\toprule
radius $r$ & outcome & compositions & time \\
\midrule
1--4 & no circuit of $\le 11$ gates & 2,725,560 & 1 s \\
5 & no circuit of $\le 12$ gates & 74,401,080 & 31 s \\
6 & no circuit of $\le 13$ gates & 2,139,800,400 & 14 min 51 s \\
7 & no circuit of $\le 14$ gates & 60,670,409,880 & 6 h 52 min \\
8 & circuit of 15 gates (full scan) & 3,336,872,543,400 & about 250 h \\
\bottomrule
\end{tabular}
\end{table}

% ============================================================
\section{Results}
\label{sec:results}
% ============================================================

\begin{figure}[t]
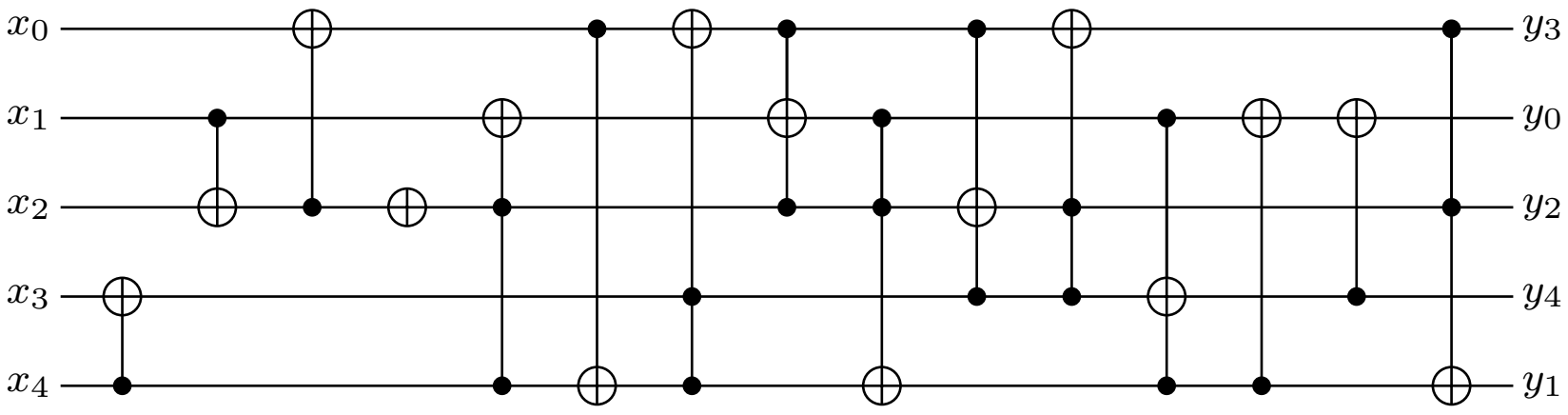

\centering
\circuit{
\wiresfive{15}{3}{0}{2}{4}{1}
\gC{1}{5}{4}
\gC{2}{2}{3}
\gC{3}{3}{1}
\gN{4}{3}
\gT{5}{5}{3}{2}
\gC{6}{1}{5}
\gT{7}{5}{4}{1}
\gT{8}{3}{1}{2}
\gT{9}{3}{2}{5}
\gT{10}{4}{1}{3}
\gT{11}{4}{3}{1}
\gT{12}{5}{2}{4}
\gC{13}{5}{2}
\gC{14}{4}{2}
\gT{15}{3}{1}{5}
}
\caption{A circuit of 15 NCT gates (1 NOT, 6 CNOT, 8 Toffoli) for the Ascon S-box, optimal by
the Main Result.
The input bits $x_0,\dots,x_4$ enter on the left ($x_0$ the most significant bit); output bit $y_j$ of $S(x)$ is
read on the right from the line marked $y_j$.
Checked by simulation on all 32 input values.}
\label{fig:circuit}
\end{figure}

All runs used one AMD Ryzen~9 9900X3D processor (12 cores, 22 worker threads) with at most 11 GB of memory.
Table~\ref{tab:search} lists the search around the Ascon S-box.
Radii 1 to 7 found no hit, so by Lemma~\ref{lem:mitm} no circuit of at most 14 gates exists; radius~5 alone
repeats the bound of Lin et al.\ and Guo et al.\ (no circuit of at most 12 gates) in 31 seconds after the table is
built.
For comparison, Guo et al.\ report 244,632 to 450,961 seconds for their exact-12-gate instance on an Intel Xeon Gold
6330~\cite[Table~5]{guo2026smt}; the machines and methods differ, so the times are only indicative.
Radius 8 found the circuit in Figure~\ref{fig:circuit} after $1.04 \times 10^{12}$ compositions in the second of two
sessions (the first was stopped by a power outage after 134 hours and resumed from a safe point).
Together with the exhausted radius 7 this proves the Main Result.

\paragraph{Validation.}
The table and the search were checked in three ways.
First, the free-output table agrees with the fixed-output table up to 5 gates (Section~\ref{sec:method}), and the
fixed-output tables built by the same program on four lines reproduce the gate counts of Golubitsky and
Maslov~\cite[Table~4]{golubitsky2010}.
Second, the program reproduces the optimum of Guo et al.\ for KECCAK $\chi$: radius 5 excludes 12 gates in
30 seconds and radius 6 returns a circuit of 13 gates (5 CNOT, 8 Toffoli), 20 minutes in total including the table.
Third, the circuit in Figure~\ref{fig:circuit} was simulated on all 32 input values by the program and, independently, by a
separate script that computes $S$ from the bit-sliced specification.

\paragraph{Toffoli count.}
The circuit in Figure~\ref{fig:circuit} uses 8 Toffoli gates, more than the 7 of the 16-gate circuit of Guo et al.\
and above the lower bound of 5 Toffoli gates that they derive from the algebraic normal form of~$S$.
To decide whether a circuit of 15 gates can have fewer, radius 8 was scanned to the end instead of stopping at the
first hit.
Every circuit of 15 gates for some $\pi S$ splits into its first 7 gates, a function of the table, and its last 8
gates, and as in the proof of Lemma~\ref{lem:mitm} the scan meets the corresponding $a$ with $\cf(a) = 8$ up to an
output relabeling.
For every hit the program computes the least number of Toffoli gates over all 7-gate circuits of $b$ and all 8-gate
circuits of $a$, by a recursion over the gates that lower the gate count by one.
The scan has a single hit, with least count 8.
Hence every circuit of 15 gates for the Ascon S-box has at least 8 Toffoli gates: at 15 gates the circuit of
Figure~\ref{fig:circuit} is optimal in the Toffoli count as well, and the seventh Toffoli gate of Guo et al.\ is
paid for with a sixteenth gate.
The depth was not minimized: in the full-depth measure of Guo et al., where a NOT or CNOT gate counts 1 and a
Toffoli gate counts~7~\cite[Table~1]{guo2026smt}, the circuit in Figure~\ref{fig:circuit} has depth 61, against
53, 52 and 51 for their circuits of 16, 18 and 19 gates~\cite[Table~10]{guo2026smt}.
With one ancilla line Guo et al.\ give a circuit of 16 gates with 5 Toffoli gates and full depth 37, which meets
their lower bound on the Toffoli count; the Main Result and the bound of 8 Toffoli gates concern circuits
on five lines without ancilla.

% ============================================================
\section{Conclusion}
\label{sec:conclusion}
% ============================================================

The Ascon S-box needs exactly 15 NCT gates without ancilla lines, which closes the interval $13 \le \cf(S) \le 16$
left open in~\cite{guo2026smt}.

The main difference to the solver-based bounds is in the cost of a lower bound.
An exact-$G$ SAT or SMT instance decides one gate count for one function, and its solving time grows quickly with
$G$: excluding 12 gates took 2.8 to 5.2 days for Ascon and about two months for KECCAK
$\chi$~\cite{guo2026smt}.
The table of Table~\ref{tab:layers} is built once, in minutes, and is shared by all targets; with it the same two
bounds take 31 and 30 seconds, and every further radius multiplies the work by a factor of about 30
(Table~\ref{tab:search}).
On five lines this decides gate counts up to $2K = 14$ in hours and up to 15 in days, so exhaustive search is a
practical alternative to SAT and SMT encodings for lower bounds on 5-bit S-boxes.

The result concerns one S-box on its own five lines.
It does not give a lower bound for a circuit of the whole substitution layer of Ascon, 64 copies of $S$ on 320
lines, since a circuit for the layer may use gates acting on several copies at once.

The program and the logs of every run are available from the authors.

\bibliographystyle{unsrt}
\bibliography{references}

\begin{thebibliography}{1}

\bibitem{grover1996}
Lov~K. Grover.
\newblock A fast quantum mechanical algorithm for database search.
\newblock In {\em Proc.\ 28th Annual ACM Symposium on Theory of Computing
  (STOC)}, pages 212--219. ACM, 1996.

\bibitem{lin2026sat}
Da~Lin, Chunli Yang, Shengyuan Xu, Shizhu Tian, and Bing Sun.
\newblock On the construction of quantum circuits for {S}-boxes with different
  criteria based on the {SAT} solver.
\newblock {\em Quantum Information Processing}, 25(2):39, 2026.

\bibitem{guo2026smt}
Youbo Guo, Fengrong Zhang, Lei Liao, Yongzhuang Wei, Baocang Wang, and Xiaogang
  Zhou.
\newblock Novel {SMT} encoding for quantum circuit optimization.
\newblock Cryptology ePrint Archive, Paper 2026/1815, 2026.

\bibitem{golubitsky2010}
Oleg Golubitsky and Dmitri Maslov.
\newblock A study of optimal 4-bit reversible {Toffoli} circuits and their
  synthesis.
\newblock {\em IEEE Trans.\ on Computers}, 61(9):1341--1353, 2012.

\bibitem{grosse2009exact}
Daniel Grosse, Robert Wille, Gerhard~W. Dueck, and Rolf Drechsler.
\newblock Exact multiple-control {Toffoli} network synthesis with {SAT}
  techniques.
\newblock {\em IEEE Trans.\ on Computer-Aided Design of Integrated Circuits and
  Systems}, 28(5):703--715, 2009.

\bibitem{dobraunig2021ascon}
Christoph Dobraunig, Maria Eichlseder, Florian Mendel, and Martin
  Schl{\"a}ffer.
\newblock {Ascon} v1.2: Lightweight authenticated encryption and hashing.
\newblock {\em Journal of Cryptology}, 34(3):33, 2021.

\bibitem{nist2025ascon}
{National Institute of Standards and Technology}.
\newblock {Ascon}-based lightweight cryptography standards for constrained
  devices.
\newblock Special Publication 800-232, NIST, 2025.

\end{thebibliography}

\end{document}